\pdfoutput=1
\documentclass[11pt,a4paper]{article}
\usepackage[utf8]{inputenc}
\usepackage[T1]{fontenc}
\usepackage{lmodern,microtype}
\usepackage{amsmath,amssymb,amsthm,mathtools}
\usepackage[margin=1in]{geometry}
\usepackage{booktabs,enumitem,graphicx,placeins}
\usepackage[font=small,labelfont=bf]{caption}
\usepackage{xcolor}
\definecolor{linkblue}{HTML}{214F63}
\usepackage[colorlinks=true,allcolors=linkblue,bookmarksnumbered=true,pdfencoding=auto]{hyperref}
\hypersetup{pdftitle={Opaque Geoblocking, Perceived Ban Risk, and Gray-Market Circumvention},pdfauthor={Haotian Ding}}
\newtheorem{proposition}{Proposition}
\newtheorem{corollary}{Corollary}
\ifdefined\pdfglyphtounicode
  \pdfglyphtounicode{parenleftbig}{0028}
  \pdfglyphtounicode{parenleftbigg}{0028}
  \pdfglyphtounicode{parenrightbig}{0029}
  \pdfglyphtounicode{parenrightbigg}{0029}
  \pdfglyphtounicode{bracketleftbig}{005B}
  \pdfglyphtounicode{bracketleftbigg}{005B}
  \pdfglyphtounicode{bracketrightbig}{005D}
  \pdfglyphtounicode{bracketrightbigg}{005D}
  \pdfglyphtounicode{braceleftbig}{007B}
  \pdfglyphtounicode{braceleftbigg}{007B}
  \pdfglyphtounicode{bracerightbig}{007D}
  \pdfglyphtounicode{bracerightbigg}{007D}
  \pdfglyphtounicode{integraldisplay}{222B}
\fi
\allowdisplaybreaks[1]
\setlist[enumerate]{itemsep=2pt,topsep=5pt}
\title{\textbf{Opaque Geoblocking, Perceived Ban Risk,\\and Gray-Market Circumvention}}
\author{Haotian Ding\thanks{School of Finance, Renmin University of China, Beijing, China. Email: \texttt{dht6188@ruc.edu.cn}.}}
\date{December 2026}
\begin{document}
\maketitle
\begin{abstract}
When a platform withholds the reason for a suspension, can it deter users yet increase successful access from restricted regions? We study users who can pay a setup cost and choose between two technologies with different prices and detection rates. A perceived risk of permanent exclusion discourages entry and induces some entrants to buy the harder-to-detect technology. We derive the change in successful access for a general valuation distribution and obtain a switching threshold under uniform valuations. If users attribute repeat suspensions using a public statistic available only when the cheaper technology is used, the same fundamentals can support two outcomes with opposite effects of opacity. A proxy monopolist gains when competition with the cheaper tool sets its marginal buyer's willingness to pay under both regimes. It can lose when opacity makes staying out the relevant alternative. The results distinguish a fall in the number of attempts from an improvement in enforcement.
\end{abstract}

\section{Introduction}

Geographic access rules pose two decisions for a restricted user. Is the service worth the cost of gaining access? And, if so, how much is it worth paying to avoid detection? The distinction matters to a platform that counts successful visits. A policy that discourages marginal users may also induce those who remain to buy more effective tools. The platform may then face fewer attempted visits and more successful ones.

Digital services supply a concrete setting. Anthropic describes regional access restrictions and reports that some companies in restricted regions have continued to obtain access through subsidiaries elsewhere \cite{anthropic2025}. The company also reports third-party resale of access in a set of commercial distillation campaigns \cite{anthropic2026}. Individual users in restricted markets similarly seek access through commercial virtual private networks (VPNs) and residential proxies, sharing suspension ``post-mortems'' on social media when accounts are closed without explanation. A user who experiences repeated suspensions might attribute them to continuing exposure of an easily detected VPN pool, or to a lasting penalty attached to an account or device identifier (such as a hardware serial number). Repeated exposure and true state dependence can produce similar patterns in outcomes \cite{heckman1981heterogeneity}. These explanations give different incentives to pay for a costlier technology. We use them to study disclosure; the actual detection process in the model is a maintained assumption about a hypothetical platform.

Users in the model differ in how much they value a successful visit. They pay a one-time setup cost and a recurring technology cost. One technology is inexpensive and easy to detect. The other costs more and succeeds more often. Under transparency, users know that a suspension lasts one period. Under opacity, users assign a positive chance to permanent exclusion after a suspension and regard this risk as lower with the costlier tool. We first take these perceptions as given, then ask which attributions can be sustained by a public record of repeat suspensions.

The main result separates losses at the entry margin from gains at the technology margin. The former depend on how many marginal users leave and how often they previously succeeded. The latter depend on how many users upgrade and how much upgrading improves their chances of success. With uniform valuations and both tools in use, the upgrading cutoff is independent of the common setup cost. As that cost rises, the entry response grows until it outweighs the gain from upgrading. We obtain an exact switching point; with a general distribution, the two terms also depend on the mass of users near each cutoff.

The availability of public evidence changes what the platform can infer from this result. When users still try the cheaper tool, its repeat-suspension rate pins down a perceived risk under a simple attribution rule. When nobody tries it, the statistic is missing. Over an interval of setup costs, both outcomes are consistent with the same underlying risks and preferences. At one and the same enforcement intensity, disclosure can therefore be ranked in opposite ways. The extension to monopoly pricing yields a related distinction. If the marginal proxy buyer would otherwise choose the cheaper tool, a greater fear of permanent exclusion can raise the proxy seller's price and profit. If the buyer would otherwise stay out, fear of exclusion can reduce both.

\subsection*{Related literature}

When does hiding an enforcement rule improve compliance? Classic deterrence theory takes detection schedules as known \cite{becker1968crime}, whereas Lazear shows that the value of announcing what will be monitored depends on the cost of responding to the incentive \cite{lazear2006speeding}. In a multitask contract, uncertainty over which task will be rewarded can limit gaming at the cost of making compensation riskier \cite{ederer2018}. Strategic classification offers a closer comparison. Ghalme et al. derive conditions under which concealing a classifier increases its prediction error, and Wang et al. show how disclosure can raise a firm's surplus even when users adapt strategically \cite{ghalme2021,wang2023}. Nussim and Tabbach show that stronger enforcement can induce enough expenditure on avoidance to undermine deterrence \cite{nussim2009}. Here the objective is successful restricted access. At a fixed enforcement intensity, disclosure affects both the number of people who enter and the probability that those who enter succeed. A change in the valuation distribution can shift the balance between the two.

Beliefs matter because the cost of a suspension depends on how long users expect it to last. Fudenberg and Levine distinguish beliefs tested on the path of play from conjectures about untried actions, and study how a lack of experimentation can sustain the latter \cite{fudenberg1993self,fudenberg2006superstition}. Esponda and Pouzo connect behavior to the fit of a subjective model on the observations it generates, first in static games and subsequently in Markov decision problems \cite{esponda2016berk,esponda2021}; Bohren and Hauser characterize social learning when agents interpret public signals through misspecified models \cite{bohren2021learning}. Barsotti and Santos study a different source of feedback, in which users of an opaque classifier imitate neighbors \cite{barsotti2026}. We give users one public statistic for attributing repeat suspensions. Their technology choices determine whether that statistic is available. Two outcomes consistent with the same attribution rule can rank disclosure policies in opposite orders.

Evidence on digital restrictions distinguishes the existence of geographic barriers from the behavioral response to them. Du et al. measure websites that restrict access from China, including AI-related sites \cite{geowatch2026}. Khan et al. document variation in how commercial VPN providers serve geographically restricted streaming markets \cite{khan2023}. In the United Kingdom, blocking a single piracy site shifted visits toward other piracy sites and VPN sites, whereas broader blocks increased use of legal subscription services \cite{danaher2020}. Anthropic has published regional restrictions and reported that third-party proxies were used in large-scale violations of those restrictions \cite{anthropic2025,anthropic2026}. These observations motivate differences in access technology. Eslami et al. elicit users' explanations for social-feed rankings \cite{eslami2016first}. In an access setting, the analogous evidence would be users' expectations about the duration of a suspension.

Chen and Png model the copyright holder's pricing and detection choices for information goods \cite{chen2003information}. A separate question arises when a third party sells the means of circumvention. Gathmann finds that tighter border enforcement changed the prices paid to intermediaries as well as the routes chosen by migrants \cite{gathmann2008}. Damjanovic and Ulph show that stronger competition among providers of tax-minimization schemes lowers prices and increases the share of noncompliant taxpayers \cite{damjanovic2010}. Our pricing extension asks how disclosure changes a seller's profit when a customer can choose a cheaper technology or forgo access. The marginal customer's alternative determines whether fear of permanent exclusion increases or decreases willingness to pay for the premium tool.

\section{The model}\label{sec:model}

A platform serves users in discrete time $t=0,1,\ldots$. A unit mass of users in a restricted region have persistent valuations $v\in[0,\bar v]$ for a period of access, measured relative to their outside option. The valuation distribution is $G$; closed-form results use the uniform distribution. Users discount at $\delta\in(0,1)$. At date zero the platform commits to disclosure $\tau\in\{T,O\}$ and enforcement intensity $e$. For the fixed-policy analysis $0<e<1$; zero enforcement is also available in the policy problem. 

\paragraph{Access and detection.}
To participate, a user pays a one-time setup cost $F>0$. An active user chooses $L$, a technology with per-period cost $c_L>0$, or $H$, a harder-to-detect technology with cost $c_H>c_L$. Commercial proxies provide one application. The true probabilities of detection are $q_L=e$ and $q_H=\alpha e$, with $0<\alpha<1$. Detection costs the user that period's access. It leaves future detection probabilities unchanged, and re-registration entails no extra cost. A user pays $c_a$ whenever attempting access, so true expected flow surplus from technology $a$ is $(1-q_a)v-c_a$. Staying out yields zero.

\paragraph{Perceived risk.}
Transparent disclosure makes the one-period nature of a suspension common knowledge. Under opacity, users know the current detection probabilities but assign a risk of losing all future access to a current suspension. Their perceived probabilities conditional on suspension are $\gamma$ with tool $L$ and $\beta\gamma$ with tool $H$, for $\gamma\in[0,1]$ and $0\le\beta<1$. Thus the perceived per-period survival factors are $1-e\gamma$ and $1-\alpha e\beta\gamma$. Write
\[
 \Delta_T=1-\delta,\qquad
 \Delta_L=1-\delta+\delta e\gamma,\qquad
 \Delta_H=1-\delta+\delta\alpha e\beta\gamma .
\]
The user compares the perceived values of stationary participation plans and the outside option. Their decision values are
\begin{equation}
 U_a^T(v)=\frac{(1-q_a)v-c_a}{\Delta_T}-F,\qquad
 U_L^O(v)=\frac{(1-e)v-c_L}{\Delta_L}-F,\qquad
 U_H^O(v)=\frac{(1-\alpha e)v-c_H}{\Delta_H}-F .
 \label{eq:decision-values}
\end{equation}
These values discount each future flow by the subjective probability of continued access. For a fixed attribution, a type chooses the plan with the highest nonnegative value and uses that tool on each actual attempt. Actual suspensions last one period, so every participant is eligible again the following period. This separates the perceived duration used to value a plan from the success rate used to count visits. Section~\ref{sec:core} specifies the public statistic used to form an attribution; private individual histories do not enter that rule.

\paragraph{Platform objective.}
Let $M$ be the expected mass of restricted users accessing the platform successfully in a period. The platform minimizes $\lambda M+C(e)$, where $\lambda>0$ is the compliance loss per successful visit. The resource and false-positive costs of greater intensity enter $C$. We take $C$ to be continuous at zero, increasing and twice continuously differentiable on $(0,1)$, with $C''>0$, $C'(0)=0$ and $\lim_{e\uparrow 1}C'(e)=\infty$. A per-period objective suffices because policies and actual access rates are stationary. Section~\ref{sec:intermediary} replaces the exogenous cost of $H$ with the price set by an intermediary.

\section{Technology choice and the effect of disclosure}\label{sec:core}

Fix enforcement intensity $e$. Let $G$ be a continuous, strictly increasing valuation distribution on $[0,\bar v]$, extended by zero below its support and by one above it. We first compare disclosure regimes at a given perceived risk $\gamma$. We then determine which values of $\gamma$ are consistent with the public evidence available under opacity.

\subsection{Participation and technology choice}

Write $v_{0L}^\tau$ and $v_{0H}^\tau$ for the valuations at which each technology just covers its entry cost, and $v_{LH}^\tau$ for the valuation at which the two technologies yield equal perceived payoffs. A superscript $T$ denotes transparency and a superscript $O$ denotes opacity. Under transparency the cutoffs are
\[
 v_{0L}^T=\frac{c_L+\Delta_T F}{1-e},\qquad
 v_{0H}^T=\frac{c_H+\Delta_T F}{1-\alpha e},\qquad
 v_{LH}^T=\frac{c_H-c_L}{(1-\alpha)e}.
\]
For the fixed-policy comparisons in this section, assume
\begin{equation}
  v_{0L}^T<v_{LH}^T<\bar v .\label{eq:baseline-segmentation}
\end{equation}
Low valuations then stay out, intermediate valuations adopt $L$, and high valuations adopt $H$. With uniform valuations, the mass of successful users per period equals
\begin{equation}
 M(T,e)=\frac{(1-\alpha e)\bar v-c_H-\Delta_T F}{\bar v}
       =\frac{(1-\alpha e)(\bar v-v_{0H}^T)}{\bar v}.
 \label{eq:uniform-transparent}
\end{equation}
Here the extra participation made possible by $L$ exactly offsets its lower success rate. This cancellation uses the uniform distribution.

Under opacity the cutoffs are
\begin{align}
 v_{0L}^O&=\frac{c_L+\Delta_L F}{1-e},\qquad
 v_{0H}^O=\frac{c_H+\Delta_H F}{1-\alpha e},\nonumber\\
 v_{LH}^O&=\frac{c_H\Delta_L-c_L\Delta_H}{e\Omega},\qquad
 \Omega=(1-\alpha)\Delta_T+
    \delta\gamma\big[(1-\alpha e)-\alpha\beta(1-e)\big].
 \label{eq:opaque-cutoffs}
\end{align}
The denominator $e\Omega=(1-\alpha e)\Delta_L-(1-e)\Delta_H$ is positive. Define
\begin{equation}
 F_{\rm col}(e,\gamma)
    =\frac{c_H(1-e)-c_L(1-\alpha e)}{e\Omega},\qquad
 F_{\rm sw}(e,\gamma)=(1-\alpha\beta)F_{\rm col}(e,\gamma).
 \label{eq:thresholds-F}
\end{equation}
Technology $L$ has positive demand precisely when $F<F_{\rm col}(e,\gamma)$. Then the entry and upgrade cutoffs are $v_{0L}^O$ and $v_{LH}^O$. For $\gamma>0$, entry requires a higher valuation and upgrading requires a lower valuation than under transparency. At and above $F_{\rm col}$, entrants adopt $H$ and the entry cutoff is $v_{0H}^O$. If that cutoff reaches $\bar v$, aggregate entry is zero.

\subsection{The balance between deterrence and upgrading}

Let $\Delta M=M(O,e;\gamma)-M(T,e)$. When both technologies operate under opacity, the change in successful access for any $G$ is
\begin{align}
 \Delta M={}&-(1-e)\big[G(v_{0L}^O)-G(v_{0L}^T)\big]\nonumber\\
 &+(1-\alpha)e\big[G(v_{LH}^T)-G(v_{LH}^O)\big].
 \label{eq:general-change}
\end{align}
The first term counts successful visits lost when marginal users leave. The second counts the additional successes of users who upgrade to a technology with a lower detection rate. Their relative magnitudes depend on the mass of users near the two margins.

\begin{proposition}[Disclosure at a fixed belief]\label{prop:fixedbelief}
Suppose valuations are uniform, \eqref{eq:baseline-segmentation} holds and $\gamma>0$. Then
\begin{equation}
 \Delta M=
 \begin{cases}
 \dfrac{\delta\gamma e}{\bar v}\big(F_{\rm sw}-F\big),
     &F<F_{\rm col},\\[5pt]
 -\min\!\left\{M(T,e),\dfrac{\alpha\beta\delta\gamma eF}{\bar v}\right\},
     &F\ge F_{\rm col}.
 \end{cases}
 \label{eq:uniform-change}
\end{equation}
With both technologies active, opacity raises successful access below $F_{\rm sw}$, lowers it above $F_{\rm sw}$, and leaves it unchanged at equality. After $L$ exits, opacity strictly lowers successful access if $\beta>0$ and leaves it unchanged if $\beta=0$.
\end{proposition}

When $\beta=0$, opacity leaves the value of $H$ unchanged. Under uniform valuations, the composition effect then outweighs the loss of participants whenever $L$ remains active. For a general $G$, equation~\eqref{eq:general-change} continues to identify the two margins. Its sign also depends on how much probability each affected interval contains.

\subsection{Public reports and consistent beliefs}

The public statistic is the fraction of retries with $L$ that end in suspension, among users whose previous attempt with $L$ also ended in suspension. Assume the reports are representative of those attempts, with enough observations for the frequency to equal $e$ whenever $L$ has positive demand. If $L$ has zero demand, the statistic is unavailable. Although users take the overall per-period suspension rate $e$ as given when evaluating $L$, they misinterpret its source across retries: expecting a freshly registered account on a rotated $L$ node to face only a lower idiosyncratic baseline risk $0<\tilde q<e$ (overlooking that commercial VPN pools share correlated IP-subnet reputation), the attribution rule models the repeat-suspension statistic as $\gamma+(1-\gamma)\tilde q$. When the statistic exists, users choose $\gamma$ to fit its Bernoulli distribution. When it is unavailable, the rule imposes no restriction on $\gamma$. Users carry the resulting attribution into their decision values $U_a^O$.

A \emph{consistent outcome} consists of a belief and user choices that maximize those decision values, with the belief satisfying the attribution rule for the evidence the choices generate. This is a reduced-form model of attribution to one public statistic. Establishing a dynamic Berk--Nash equilibrium with private histories would also require a subjective transition law for successive attempts, an observation rule for individual users, and optimal continuation choices following each observation \cite{esponda2016berk,esponda2021}. Those requirements matter, for example, if users draw inferences from repeated successes with $H$ when $\beta>0$.

\begin{proposition}[Consistent outcomes under opacity]\label{prop:attribution}
Under \eqref{eq:baseline-segmentation} and $0<\tilde q<e$, write
\[
 \gamma^*(e)=\frac{e-\tilde q}{1-\tilde q},\qquad
 F_1=F_{\rm col}(e,1),\qquad
 F_*=F_{\rm col}(e,\gamma^*(e)).
\]
Then $F_1<F_*$ and the consistent outcomes are as follows.
\begin{enumerate}[label=(\roman*),leftmargin=*]
 \item If $F<F_1$, the unique consistent belief is $\gamma^*(e)$, and both technologies have positive demand.
 \item If $F_1\le F<F_*$, the interior outcome with belief $\gamma^*(e)$ coexists with every outcome in which $F\ge F_{\rm col}(e,\gamma)$ and $L$ has zero demand.
 \item If $F\ge F_*$, precisely the beliefs satisfying $F\ge F_{\rm col}(e,\gamma)$ are consistent, and $L$ has zero demand in every outcome.
\end{enumerate}
The consistent beliefs with zero demand for $L$, when they exist, form an upper interval in $[0,1]$.
\end{proposition}

With $\tilde q$ fixed, stronger enforcement raises the fitted belief wherever reports are observed. A larger $\bar v$ has a different implication. With uniform valuations and both technologies active, the share of entrants choosing $H$ equals $(\bar v-v_{LH}^O)/(\bar v-v_{0L}^O)$, which rises toward one. At every finite $\bar v$ in this regime the mass using $L$ remains positive, so the public statistic remains available.

\begin{figure}[htbp]
 \centering
 \includegraphics[width=.86\textwidth]{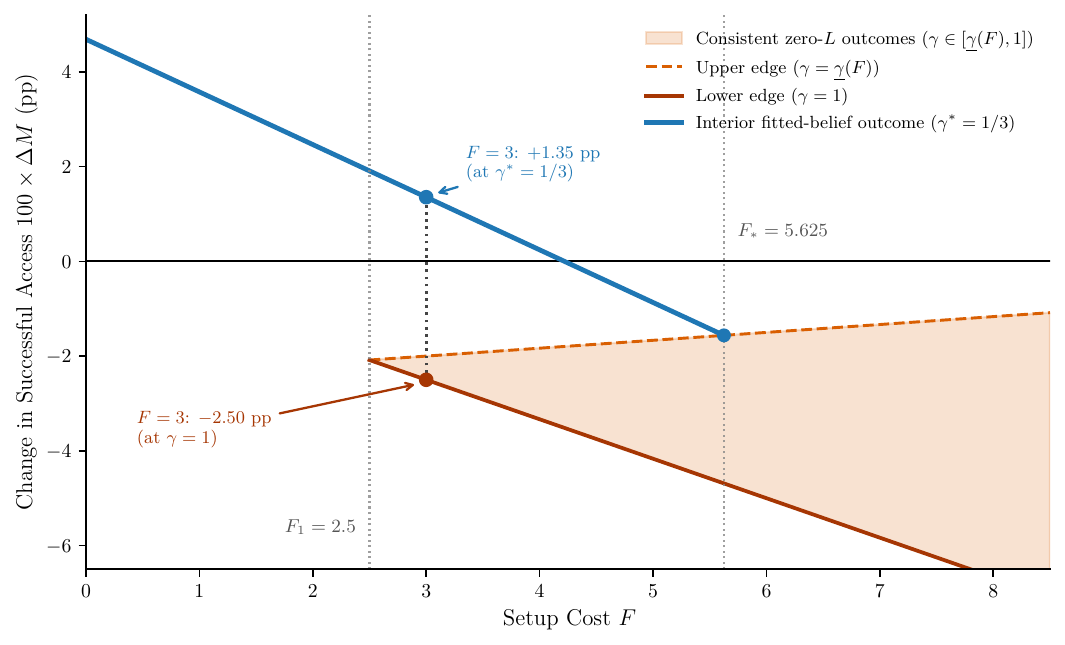}
 \caption{Change in successful access under opacity as setup cost varies. The fitted-belief curve uses $\gamma^*=1/3$ and ends where $L$ loses positive demand. The shaded band gives the range across all consistent beliefs with zero demand for $L$. The lower edge corresponds to $\gamma=1$. Changes are in percentage points relative to transparency. At $F=3$ the possible changes have opposite signs. Parameters are $e=\alpha=\beta=0.5$, $\delta=0.8$, $\tilde q=0.25$, $c_L=1$, $c_H=3$, and $\bar v=12$.}
 \label{fig:policy-branches}
\end{figure}

\begin{figure}[htbp]
 \centering
 \includegraphics[width=.86\textwidth]{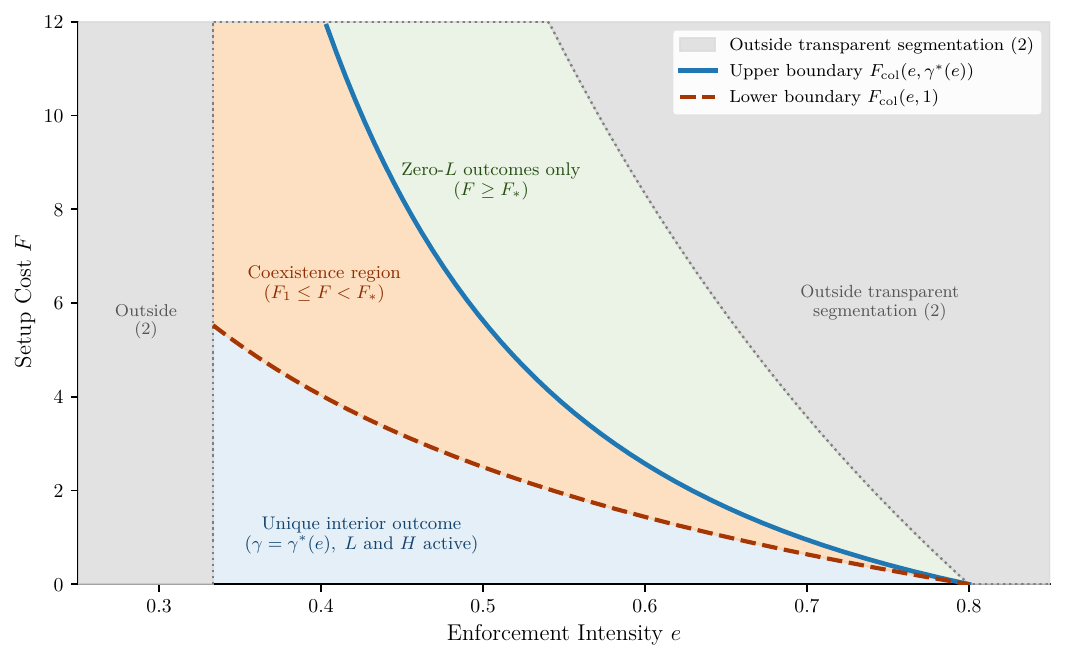}
 \caption{Consistent outcomes by enforcement intensity and setup cost. The lower boundary is $F_{\rm col}(e,1)$ and the upper boundary is $F_{\rm col}(e,\gamma^*(e))$. Both outcomes coexist between the boundaries, including the lower boundary. Intensity satisfies $e>\tilde q$. Gray shading marks values outside the transparent segmentation in \eqref{eq:baseline-segmentation}. Parameters are $\alpha=\beta=0.5$, $\delta=0.8$, $\tilde q=0.25$, $c_L=1$, $c_H=3$, and $\bar v=12$.}
 \label{fig:belief-regimes}
\end{figure}

The coexisting outcomes can reverse the comparison of disclosure policies. Take $e=\alpha=\beta=1/2$, $\delta=0.8$, $\tilde q=1/4$, $c_L=1$, $c_H=3$, $\bar v=12$, and $F=3$. Here $F_1=2.5$ and $F_*=5.625$. At the fitted belief $\gamma^*=1/3$, both technologies operate and successful access rises from $0.4500$ under transparency to $0.4635$ under opacity. A belief of $\gamma=1$ also sustains an outcome with no $L$ users, in which successful access falls to $0.4250$. The platform's ranking of disclosure policies at this $e$ thus depends on which outcome users coordinate on. Figure~\ref{fig:policy-branches} shows how the comparison varies with $F$. Figure~\ref{fig:belief-regimes} locates the region of coexistence across enforcement intensities.

\FloatBarrier

\section{Enforcement and disclosure policy}\label{sec:policy}

We use uniform valuations for the remainder of the analysis. Enforcement changes which technologies are used. At low intensity, even the highest type may prefer $L$. At high intensity, all users may stay out. To compare policies, write $s_L=1-e$ and $s_H=1-\alpha e$ for actual success probabilities. Let $d_a^\tau$ denote the denominator in the perceived continuation value, with $d_L^T=d_H^T=\Delta_T=1-\delta$, $d_L^O=\Delta_L$ and $d_H^O=\Delta_H$.

\begin{proposition}[Transparent enforcement]\label{prop:policy-envelope}
For every $e\in(0,1)$, the transparent success mass is
\begin{equation}
 M(T,e)=
 \max\left\{0,\ s_L-\frac{c_L+\Delta_T F}{\bar v},\
                   s_H-\frac{c_H+\Delta_T F}{\bar v}\right\}.
 \label{eq:policy-envelope}
\end{equation}
The platform's transparent loss is strictly convex. If $\bar v>c_L+\Delta_T F$, it has a unique interior minimizer. On a smooth branch where the highest type uses $L$ or $H$, respectively, the optimum satisfies $C'(e)=\lambda$ or $C'(e)=\lambda\alpha$. At a change of branch the optimum can occur at the kink. If $\bar v\le c_L+\Delta_T F$, nobody participates even at zero enforcement and the loss is minimized at zero intensity when this boundary is allowed.
\end{proposition}

An interior solution for $e$ can coincide with the first intensity that deters the last entrant. Conversely, when the upper type uses $H$ and the optimum stays on this smooth branch, a marginal increase in $\bar v$ leaves optimal transparent enforcement unchanged.

Under opacity, let $\gamma(e)$ be the public attribution applied at each candidate intensity. For $e\le\tilde q$, fitting the public statistic when observed gives the boundary value zero. One continuous selection for all intensities is $\gamma_0(e)=\max\{0,(e-\tilde q)/(1-\tilde q)\}$, retaining this value if the $L$ signal disappears. Other beliefs may be sustained when there is no signal. A policy comparison must specify which continuation is selected. To evaluate it on the full support, set
\[
 r_\tau=\frac{d_H^\tau}{d_L^\tau},\qquad
 k_\tau=s_H-r_\tau s_L>0,\qquad
 x_a=\frac{c_a+d_a^\tau F}{s_a},\qquad
 z=\frac{c_H-r_\tau c_L}{k_\tau}.
\]
Here $x_a$ is the entry cutoff for tool $a$ in isolation and $z$ is the switching cutoff. With $[y]_+=\max\{y,0\}$, actual market shares and successful access are
\begin{equation}
 n_L=\frac{[\min\{\bar v,z\}-x_L]_+}{\bar v},\qquad
 n_H=\frac{[\bar v-\max\{x_H,z\}]_+}{\bar v},\qquad
 M=s_L n_L+s_H n_H .
 \label{eq:policy-shares}
\end{equation}
These expressions apply even if a tool has no customers. For the continuous selection $\gamma_0$ and $\bar v>c_L+\Delta_T F$, the opaque loss also attains an interior minimum. Its minimizing intensity need not be unique.

Let $e_T$ minimize transparent loss. A sufficient condition for opacity to lower optimized total loss is
\[
 M(O,e_T;\gamma(e_T))<M(T,e_T).
\]
The platform could keep $e_T$ and benefit from changing the disclosure regime. This comparison concerns $\lambda M+C(e)$. The ordering of enforcement expenditure $C(e)$ requires a separate comparison of the optimal intensities.

\begin{proposition}[High valuations]\label{prop:policy-limit}
Hold the two tool costs and all other primitives fixed as $\bar v\to\infty$. Under either regime, any sequence of optimal intensities converges to the unique $e_\infty$ satisfying $C'(e_\infty)=\lambda\alpha$. Successful access converges to $1-\alpha e_\infty>0$. The limits hold for any admissible belief selection for which optima exist, and also for policies whose loss is within $o(1)$ of the infimum.
\end{proposition}

The conclusion follows because the mass staying out and the access advantage forgone by users of $L$ both vanish uniformly in $e$. Thus high valuations sustain successful access even with endogenous enforcement. The convergence result leaves the direction of finite changes in optimal intensity open.

\section{A gray-market intermediary}\label{sec:intermediary}

A monopolist supplies $H$ at per-period marginal cost $m\ge0$. After observing the platform's policy, it chooses $p\ge m$ in place of $c_H$. We hold the public attribution fixed during pricing. This includes the continuous selection above for which the attribution at a given $e$ is independent of $p$.

A type $v$ is willing to pay at most $A_\tau(v)=s_Hv-d_H^\tau F$ to use $H$ instead of staying out, and at most $B_\tau(v)=k_\tau v+r_\tau c_L$ to use it instead of $L$. Both conditions must hold. Demand and per-period profit at any price are
\begin{equation}
 D_H^\tau(p)=\left[1-\frac{1}{\bar v}
   \max\left\{\frac{p+d_H^\tau F}{s_H},\frac{p-r_\tau c_L}{k_\tau}\right\}\right]_+,
 \qquad \Pi_\tau(p)=(p-m)D_H^\tau(p).
 \label{eq:proxy-demand}
\end{equation}
Define the highest type's two reservation prices $P_A^\tau=A_\tau(\bar v)$, $P_B^\tau=B_\tau(\bar v)$, and the choke price $\bar p_\tau=\min\{P_A^\tau,P_B^\tau\}$. If $m\ge\bar p_\tau$, the seller earns zero. Otherwise the global optimum can be found by evaluating \eqref{eq:proxy-demand} at the endpoints of $[m,\bar p_\tau]$ and at each feasible candidate from the set
\begin{equation}
 \big\{ A_\tau(x_L),\; (m+P_A^\tau)/2,\; (m+P_B^\tau)/2 \big\}.
 \label{eq:proxy-candidates}
\end{equation}
At the first candidate, the marginal buyer is indifferent among the two tools and staying out. The other two candidates are the stationary prices when the marginal buyer's alternative is staying out or using $L$, respectively.

\begin{proposition}[Disclosure and intermediary rents]\label{prop:proxy-rents}
Fix $e$ and an opaque attribution $\gamma>0$. Suppose both regimes have strictly positive sales at their optima.
\begin{enumerate}[label=(\roman*),leftmargin=*]
\item If the monopolist's optimum in each regime lies strictly on the branch where both tools sell, then $\Pi_O^*>\Pi_T^*$ and
\begin{equation}
 p_O^*-p_T^*=\frac{1-r_O}{2}\big[(1-e)\bar v-c_L\big]>0 .
 \label{eq:proxy-premium}
\end{equation}
The premium increases linearly with $\bar v$ while these branches remain optimal.
\item If each optimum lies strictly on the branch where only $H$ sells, then $p_O^*-p_T^*=-(\Delta_H-\Delta_T)F/2$. For $\beta>0$, both price and profit are strictly lower under opacity. For $\beta=0$, both are equal.
\end{enumerate}
\end{proposition}

When the marginal buyer would otherwise use $L$, fear of permanent exclusion increases the value of switching to $H$. When the alternative is staying out, the same fear lowers willingness to pay for $H$ if $\beta>0$. The identity of the marginal buyer can itself change with disclosure. In Table~\ref{tab:proxy-reversal}, transparency sustains both technologies whereas opacity leaves only $H$ in use. Evaluating all feasible candidate prices gives a lower monopoly price, lower sales and lower profits under opacity.

\begin{table}[htbp]
\centering
\caption{A change in the marginal buyer's outside option}\label{tab:proxy-reversal}
\begin{tabular}{lcccc}
\toprule
Disclosure & Tools sold & Price & $H$ share & Profit \\
\midrule
Transparent & $L,H$ & 1.7500 & 0.3750 & 0.2813 \\
Opaque      & $H$   & 1.5413 & 0.1353 & 0.0732 \\
\bottomrule
\end{tabular}

\smallskip
\begin{minipage}{0.86\linewidth}\small
Parameters are $\bar v=10$, $F=5$, $c_L=0.5$, $m=1$, $e=0.8$, $\alpha=\beta=0.75$, and $\delta=0.9$. The public attribution under opacity is $\gamma_0=0.7$ at $\tilde q=1/3$. Quantities are fractions of the unit mass and profit is per period.
\end{minipage}
\end{table}

\begin{corollary}[Monopoly markup and platform loss]\label{cor:tacit}
At any fixed policy $(\tau,e)$ and attribution, successful restricted access $M$ is weakly decreasing in the proxy price $p$, with slope
\[
 \frac{\partial M}{\partial p}=
 \begin{cases}
  -\dfrac{s_H-s_L}{k_\tau\bar v}<0 & \text{on the interior branch where both }L\text{ and }H\text{ sell},\\[6pt]
  -\dfrac{1}{\bar v}<0 & \text{on the branch where only }H\text{ sells}.
 \end{cases}
\]
Whenever the monopolist has strictly positive sales at $p_\tau^*>m$, its markup strictly reduces successful access and platform loss relative to competitive proxy supply at $p=m$.
\end{corollary}

Thus the platform and the gray-market intermediary share a tacit interest in a higher proxy price: raising $p$ moves marginal buyers of $H$ either back to the more easily detected tool $L$ or out of the market altogether. Once demand for $H$ reaches zero, further price increases have no effect. If this comparison holds at every policy under the same attribution selection, minimizing platform loss over policies preserves the weak loss ordering, though the platform's preferred disclosure regime and enforcement spending can both change upon reoptimization.

\section{Welfare}\label{sec:welfare}

For fixed enforcement and tool prices, transparent users maximize their true discounted surplus. Hence every type's true surplus is weakly higher under transparency, and types whose choices cross a strict preference boundary lose strictly under opacity. A type induced to upgrade from $L$ to $H$ loses $(c_H-c_L)-(1-\alpha)e v$ per period in the baseline. The second term is the real value of the additional probability of successful access. A type induced to stay out loses the entire positive true surplus from its transparent choice, net of setup cost. These comparisons hold irrespective of the direction of the change in aggregate successful access.

To aggregate welfare in the intermediary model, suppose the setup cost $F$ and the per-period costs $c_L$ and $m$ are real resource costs. Let $a(v)$ be the user's actual choice, set $s_0=\kappa_0=0$, $\kappa_L=c_L$, and $\kappa_H=m$. If successful restricted access entails external harm $h$ per user-period and $C_R(e)$ is the real per-period cost of enforcement, including losses to legitimate users, discounted surplus is
\begin{equation}
 W=\int_0^{\bar v}\left[
     \frac{s_{a(v)}v-\kappa_{a(v)}}{1-\delta}
      -F\,\mathbf{1}_{\{a(v)\ne0\}}\right]\frac{dv}{\bar v}
      -\frac{C_R(e)+hM}{1-\delta}.
 \label{eq:policy-welfare}
\end{equation}
Including intermediary profits cancels the markup $p-m$ paid by buyers. A compliance penalty enters welfare through any underlying external harm attributed to access. A transfer between parties included in the welfare calculation cancels. Platform loss and social welfare can consequently rank disclosure policies differently, even when the platform's preference is strict.

\section{Conclusion}

The response to opaque geoblocking depends on two groups whose behavior moves in different directions. Users near the entry cutoff may give up access, while those near the technology cutoff may pay for a tool that succeeds more often. Which group matters more depends on the distribution of valuations, the cost of entry and the perceived consequences of using the safer tool. When evidence about the cheaper technology is generated only by its users, beliefs can sustain different policy rankings even at the same enforcement intensity.

The distinction suggests what data could discriminate between the mechanisms. A change in disclosure at a fixed enforcement rule would ideally be evaluated using attempted participation, the composition of tools among participants, and successful access. Suspension counts alone combine the first two margins with their different detection rates. For proxy pricing, observing whether the marginal customer switches tools or leaves altogether would help distinguish the cases in which opacity raises or lowers intermediary rents.

\FloatBarrier
\appendix
\section{Proofs}\label{sec:proofs}
\subsection*{Technology choice and public attribution}

\begin{proof}[Proof of Proposition~\ref{prop:fixedbelief}]
In each regime payoffs are affine in $v$. The slope of the $H$ payoff exceeds the slope of the $L$ payoff, since $1-\alpha e>1-e$ and $\Delta_H\le\Delta_L$. The zeroes and intersection of these lines give the three cutoffs in the text. For any continuous $G$, transparent successful access therefore equals
\[
 (1-e)\big[G(v_{LH}^T)-G(v_{0L}^T)\big]+(1-\alpha e)\big[1-G(v_{LH}^T)\big].
\]
For uniform $G$, insert $(1-e)v_{0L}^T=c_L+\Delta_T F$ and $(1-\alpha)e v_{LH}^T=c_H-c_L$ to obtain \eqref{eq:uniform-transparent}.

Write $A=c_H(1-e)-c_L(1-\alpha e)$. Condition~\eqref{eq:baseline-segmentation} implies $A>(1-\alpha)e\Delta_T F>0$. The opaque standalone entry cutoffs satisfy
\[
 v_{0L}^O-v_{0H}^O=\frac{Fe\Omega-A}{(1-e)(1-\alpha e)}.
\]
The upper envelope of the two payoff lines and zero includes an interval of $L$ users when $v_{0L}^O<v_{0H}^O$ and the intersection lies below $\bar v$. The intersection satisfies
\[
 v_{LH}^T-v_{LH}^O
 =\frac{\delta\gamma(1-\alpha\beta)A}{(1-\alpha)e\Omega}\ge0,
\]
so $v_{LH}^O\le v_{LH}^T<\bar v$. Thus $L$ has positive demand exactly for $F<F_{\rm col}$. In this case the difference between the two regime-specific mass formulas gives \eqref{eq:general-change}. For uniform $G$, multiplying by $\bar v$ and using the intersection difference above gives
\begin{align*}
 \bar v\Delta M
 &=-(1-e)(v_{0L}^O-v_{0L}^T)+(1-\alpha)e(v_{LH}^T-v_{LH}^O)\\
 &=-\delta\gamma eF+\delta\gamma(1-\alpha\beta)A/\Omega
 =\delta\gamma e(F_{\rm sw}-F).
\end{align*}

For $F\ge F_{\rm col}$, only $H$ can yield positive maximal payoff. With uniform valuations successful access is $(1-\alpha e)[\bar v-v_{0H}^O]_+/\bar v$, where $[x]_+=\max\{x,0\}$. Since $(1-\alpha e)(v_{0H}^O-v_{0H}^T)=\alpha\beta\delta\gamma eF$, the successful mass is $[M(T,e)-\alpha\beta\delta\gamma eF/\bar v]_+$. Subtraction gives the second line of \eqref{eq:uniform-change}. Its sign follows from $M(T,e)>0$.
\end{proof}

\begin{proof}[Proof of Proposition~\ref{prop:attribution}]
If $L$ has positive demand, the Bernoulli divergence between the observed rate $e$ and the fitted rate $\tilde q+(1-\tilde q)\gamma$ is minimized at zero divergence. The fitted rate increases strictly in $\gamma$ and ranges from $\tilde q$ to one. Its unique match is therefore $\gamma^*(e)=(e-\tilde q)/(1-\tilde q)\in(0,1)$. At this belief, $L$ has positive demand exactly when $F<F_*$. If $L$ has zero demand, the public statistic is absent, so consistency requires exactly the choice condition $F\ge F_{\rm col}(e,\gamma)$.

The coefficient of $\delta\gamma$ in $\Omega$ is $(1-\alpha e)-\alpha\beta(1-e)>0$, hence $F_{\rm col}$ is continuous and strictly decreasing in $\gamma$. Condition~\eqref{eq:baseline-segmentation} implies $F<F_{\rm col}(e,0)$. Thus beliefs with zero $L$ demand exist exactly for $F\ge F_1$. Whenever they exist they form the interval $[\underline\gamma,1]$, where $F=F_{\rm col}(e,\underline\gamma)$. Combining this interval with the positive-demand condition $F<F_*$ yields the three cases, including equality at both boundaries.
\end{proof}

\subsection*{Platform policy}

\begin{proof}[Proof of Proposition~\ref{prop:policy-envelope}]
Under transparency the value envelope in per-period units is
\[
 H(v)=\max\{0,s_Lv-c_L-\Delta_T F,s_Hv-c_H-\Delta_T F\}.
\]
Its derivative exists almost everywhere and equals the success probability of the chosen action. Since $H(0)=0$, integrating $H'$ over the uniform type distribution yields $M(T,e)=H(\bar v)/\bar v$, which gives \eqref{eq:policy-envelope}. The maximum of the three affine functions of $e$ is convex. Adding strictly convex $C$ gives strictly convex loss. When $\bar v>c_L+\Delta_T F$, the $L$ branch is strictly highest near $e=0$ because $c_L<c_H$, so the right derivative of loss at zero is $-\lambda$. Near $e=1$, every active slope of $M$ lies in $[-1,0]$ and $C'$ exceeds $\lambda$. This gives a unique interior minimum. At a kink the left and right derivatives of loss bracket zero. When $\bar v\le c_L+\Delta_T F$, both participation branches are nonpositive throughout and $C$ is increasing.
\end{proof}

For the opaque existence claim, \eqref{eq:policy-shares} follows by intersecting the entry condition $v\ge x_a$ with the switching condition $v\le z$ for $L$ or $v\ge z$ for $H$ and the type support. These shares are continuous for $0<e<1$ under $\gamma_0$. Near zero the attribution vanishes and the transparent $L$ branch applies whenever $\bar v>c_L+\Delta_T F$. Near one, $s_L\bar v<c_L$ so $L$ is unprofitable and $M=[s_H-(c_H+d_H^O F)/\bar v]_+$. The latter expression is Lipschitz near one under $\gamma_0$, whose derivative is bounded there. Since $C'(e)\to\infty$, the loss increases near one and has a minimum in the interior.

\begin{proof}[Proof of Proposition~\ref{prop:policy-limit}]
Let $n_0=1-n_L-n_H$. Every nonparticipant must have $s_H v\le c_H+d_H^\tau F\le c_H+F$. Hence $s_H n_0\le(c_H+F)/\bar v$. Any participant choosing $L$ has positive expected flow surplus and $d_H^\tau\le d_L^\tau$. If $H$ gave strictly higher flow surplus, it would also give strictly higher perceived lifetime surplus. Thus an $L$ buyer satisfies $(s_H-s_L)v\le c_H-c_L$, which gives $(s_H-s_L)n_L\le (c_H-c_L)/\bar v$. Combining the bounds yields
\[
 0\le s_H-M=s_Hn_0+(s_H-s_L)n_L
 \le \frac{2c_H-c_L+F}{\bar v}.
\]
This uniform bound on the loss difference (after multiplication by $\lambda$) applies at every enforcement intensity and every admissible attribution. The limiting objective $\lambda(1-\alpha e)+C(e)$ decreases to its unique interior minimum $e_\infty$ and increases thereafter. Outside any fixed neighborhood of $e_\infty$ its infimum strictly exceeds its value at $e_\infty$. Uniform convergence therefore places every asymptotically optimal intensity in that neighborhood. The same bound on $s_H-M$ gives convergence of successful access.
\end{proof}

\subsection*{Intermediary pricing}

\begin{proof}[Proof of Proposition~\ref{prop:proxy-rents} and the pricing claims]
A buyer must prefer $H$ both to $L$ and to staying out. The two reservation prices are increasing in $v$ and meet at $x_L$. Inverting them gives \eqref{eq:proxy-demand}. Demand is zero at and above $\bar p_\tau$. When $\bar p_\tau>m$, profit is continuous and piecewise quadratic between marginal cost and the choke price. On a segment determined by $j=A$ or $B$ it equals
\[
 (p-m)\frac{P_j^\tau-p}{b_j^\tau\bar v},\qquad
 b_A^\tau=s_H,\quad b_B^\tau=k_\tau .
\]
The branch maxima, the join, and the endpoints give the complete candidate list in \eqref{eq:proxy-candidates}.

At a strictly interior optimum on the $B$ branch in each regime, $p_\tau^*=(m+P_B^\tau)/2$. Subtraction gives \eqref{eq:proxy-premium}, since $r_T=1$ and $r_O<1$. Coexistence under transparency implies $s_L\bar v>c_L+\Delta_T F$. For the profit comparison, write $u_T$ for transparent monopoly quantity and $v_T=\bar v(1-u_T)$ for the marginal buyer. Both tools sell, hence $s_L v_T>c_L$. At quantity $u_T$, the opaque inverse demand on the extended $B$ branch exceeds the transparent price by $(1-r_O)(s_L v_T-c_L)>0$. The quadratic $u[B_O(\bar v(1-u))-m]$ attains its unrestricted maximum at the actual opaque solution by the assumed interiority there. Its value at the opaque solution is consequently strictly greater than transparent profit, even if $u_T$ lies outside the actual opaque $B$ branch. If instead both optima lie strictly on the $A$ branch, the price is $(m+P_A^\tau)/2$ and profit is $(P_A^\tau-m)^2/(4s_H\bar v)$. Both $P_A^\tau$ exceed $m$ by hypothesis. Substituting $P_A^O-P_A^T=-(\Delta_H-\Delta_T)F$ gives part~(ii).

For Table~\ref{tab:proxy-reversal}, transparent demand has its price kink at $1.5$ and its choke price at $2.5$. The optimum is the $B$-branch candidate $1.75$. Under opacity $d_L^O=0.604$, $d_H^O=0.3835$, and the price kink is $5.1225$, above the choke price of $2.0825$. The optimum is the $A$-branch candidate $1.54125$. Substituting the two prices into \eqref{eq:proxy-demand} gives the displayed quantities and profits.

Finally, on the $B$ branch changes in $p$ move the $H$--$L$ cutoff at rate $1/k_\tau$ while the participation cutoff is fixed. On the $A$ branch they move the entry cutoff at rate $1/s_H$ and all participants use $H$. Inserting these changes in \eqref{eq:policy-shares} yields the two access derivatives. Continuity at the kink and at the choke price yields the global weak ordering. If every policy has weakly lower loss under monopoly than under competition, taking the infimum preserves that ordering.
\end{proof}

\FloatBarrier

\end{document}